\documentclass[
  aps,
  prl,
  reprint,
  longbibliography,
  superscriptaddress,
  amsmath,
  amssymb
]{revtex4-2}

\usepackage{graphicx}
\usepackage{bm}

\usepackage[hidelinks]{hyperref}

\begin{document}

% ============================
% Title information
% ============================

\title{
Cell–cell friction organizes single-cell chiral activity into multicellular chirality
}

\author{Ryohei Nishizawa}

\affiliation{Laboratory for Physical Biology, RIKEN Center for Biosystems Dynamics Research, Kobe 650-0047, Japan}
\affiliation{Graduate School of Frontier Biosciences, Osaka University, Suita, Osaka, Japan.}

\author{Tomoki Ishibashi}

\affiliation{Laboratory for Physical Biology, RIKEN Center for Biosystems Dynamics Research, Kobe 650-0047, Japan}

\author{Goshi Ogita}

\affiliation{Laboratory for Physical Biology, RIKEN Center for Biosystems Dynamics Research, Kobe 650-0047, Japan}

\author{Tatsuo Shibata}

\affiliation{Laboratory for Physical Biology, RIKEN Center for Biosystems Dynamics Research, Kobe 650-0047, Japan}
\affiliation{Graduate School of Frontier Biosciences, Osaka University, Suita, Osaka, Japan.}

\date{\today}

\begin{abstract}
How chiral information propagates from molecules through cells to multicellular tissues to establish left–right asymmetry in tissues and organs remains poorly understood. 
In our experiments, cell doublets with clockwise tank-treading collectively rotate  either clockwise or counterclockwise depending on the cell–cell adhesion strength. Our model shows that effective cell–cell friction associated with relative motion at the cell-cell interface transmits chiral forces to neighboring cells, driving doublet rotation. The direction of rotation is determined by the balance between multiple velocity-dependent frictional forces. We therefore propose that mechanical interactions between cells and with their environment organize single-cell chiral activity into multicellular chirality. 
\end{abstract}

\maketitle

% \section{Introduction}

Left–right asymmetry and chirality are widespread features of living systems, spanning scales from molecules to tissues and organs~\cite{Hamada.2020}. The heart, gut, and brain are prominent examples of organs that exhibit left–right asymmetry. The proper establishment of the asymmetries is essential for organ function and arrangement. Chirality at the organ and organismal levels is believed to ultimately stem from the chiral activities of cytoskeletal components, including actin, myosin, and associated proteins~\cite{Tsikolia.2025}. This molecular-scale chirality can give rise to cell chirality~\cite{Naganathan.2014, Tee.2015}, providing a link between the molecular and multicellular scales~\cite{Wan.2011,Taniguchi.2011,Sato.2015b,Sato.2015a,Lebreton.2018,Yamamoto.2020,Tee.2023,Zhang.2024,Chen.2025,Hayakawa.2026,Li.2024}. How, then, does the handedness of individual cells influence that of multicellular systems?

A cell doublet provides a minimal multicellular system for studying how cell–cell interactions give rise to collective behaviors. Early observations showed that adherent endothelial cells form stably rotating doublets~\cite{Brangwynne.2000}. Polarity-driven spontaneous rotation has also been observed in small clusters of Madin–Darby canine kidney (MDCK) cells in both two and three dimensions~\cite{Segerer.2015,Lu.2024}. MDCK cell clusters cultured between two layers of Matrigel also exhibit a rotation with directional bias, indicating chiral symmetry breaking~\cite{Chin.2018}. More recently, chirally biased rotation has been also observed in doublets of human umbilical vein endothelial cells (HUVECs)~\cite{Badih.2025, Im.2026}, showing a difference in cellular contractile force generation between clockwise and counterclockwise rotation. 

The direction of collective rotation cannot necessarily be predicted from the handedness of individual cells alone~\cite{Huang.2020, Bhaskar.2026}. Analogous behavior has been observed in systems of interacting active spinners, where collective circulation can follow or oppose the direction of individual-particle rotation, depending on particle density, surface roughness, and the strength of the rotational drive~\cite{Workamp.2018,Lopez-Castano.2022}.

Our recent experiments provide insight into this relationship between single-cell chirality and the direction of collective rotation. 
Caco-2 human colon cancer cells exhibit intrinsic chirality~\cite{Yamamoto.2025}.
On collagen-coated glass, isolated cells spread into a circular shape without
persistent migration~\cite{Ozawa.2020}. Viewed from the apical side, their
cytoplasm and apical membrane undergo clockwise, actomyosin-driven
tank-treading that induces clockwise nuclear rotation~\cite{Yamamoto.2025}.

\begin{figure}[b]
    \centering
    \includegraphics[width=1.0\linewidth]{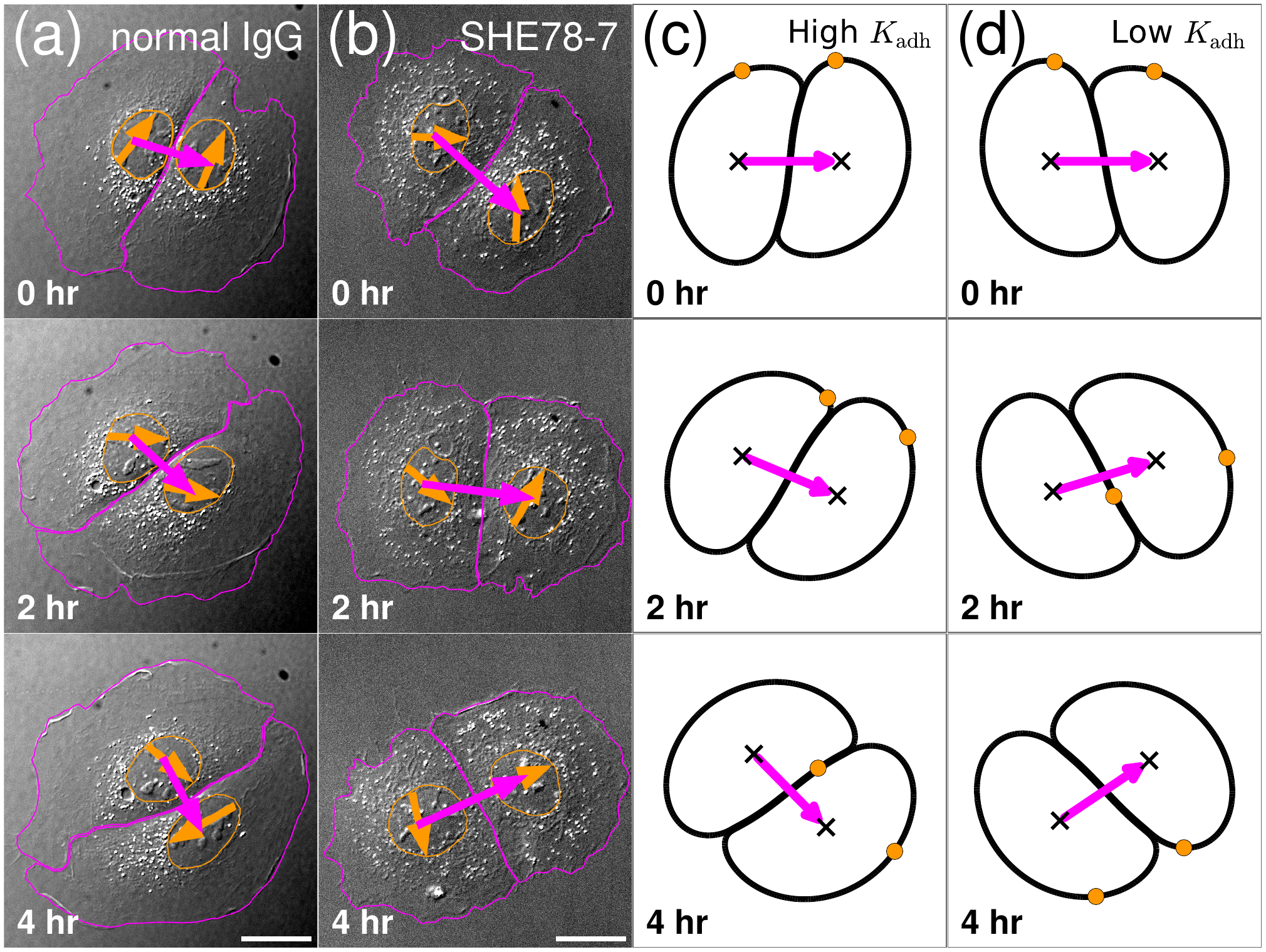}
    \caption{
    Cell doublet rotation (magenta) induced by tank-treading of individual cells (orange) in experiments and models.
    See also Movies S1-S4~\cite{SupplementalMaterial}.
    % corresponding to panels (a)-(d), respectively.
    (a,b) Time-lapse images of Caco-2 cell doublets
     treated with normal IgG (control, a) and the inhibitory antibody against E-cadherin (SHE78-7, b). Scale bars: $25\mu\mathrm{m}$.
    (c,d) Simulation results for different values of $K_{\rm adh}$ with $\eta_{sub}=1.5$ and  $K_T=0.03$~\cite{parameters}. (c) $K_{\rm adh}=8.0\times 10^{-7}$ and (d) $K_{\rm adh}=3.0\times 10^{-7}$.  
    }
    \label{fig:phenomena}
\end{figure}

In colonies of these epithelial-like cells, we observed clockwise collective
rotation as cells migrated around the colony center
(Fig.~\ref{fig:phenomena}(a))~\cite{Ishibashi.2026}.
Inhibiting myosin II with blebbistatin suppressed colony rotation, suggesting
that single-cell chiral activity drives collective rotation~\cite{Ishibashi.2026}.
Blocking E-cadherin-mediated adhesion with an antibody reversed colony rotation
without altering the handedness of individual cells
(Fig.~\ref{fig:phenomena}(b))~\cite{Ishibashi.2026}.

To determine how cell–cell adhesion organizes collective rotation and what sets its direction, we analyzed the model of a chiral cell doublet proposed in~\cite{Ishibashi.2026}.
We find that effective friction arising from adhesion mediates the transmission of chiral forces at both the cell–cell and cell–substrate interfaces. The balance between these interfacial forces determines the direction of doublet rotation. This direction therefore depends on the strengths of cell–cell and cell–substrate adhesion, as well as the magnitude of the active force.

We focus on activity at the cell periphery, where the cell cortex generates and transmits active forces in the clockwise direction. Two cells adhere to one another through adherens junctions to form a doublet. These adhesive contacts mediate the transmission of chiral forces between the cells. The cells also adhere to the substrate through focal adhesions, which are located primarily along the doublet periphery and are poorly developed near the cell–cell interface~\cite{Ishibashi.2026}.

We model each cell as a polygon with multiple vertices, providing a coarse-grained description of the cell periphery, including the plasma membrane and actin cortex~(see Fig. \ref{fig:model}(a) in End Matter). Cell shape is maintained by internal forces associated with area elasticity, line elasticity, and bending rigidity. To allow doublet formation, we introduce an adherent interaction force between vertices belonging to different cells.  Focal adhesions give rise to a velocity-dependent effective frictional force at the cell–substrate interface~\cite{TAWADA.1991,Gardel.2008,Sens.2020}.

The force balance equation for vertex $i$ of cell $\alpha$, with position $\mathbf{r}_i^{\alpha}$, is then given by
\begin{equation}
    \mathbf{0} = - \eta_i^{\alpha}\dot{\mathbf r}_i^{\alpha}
    -\frac{\partial U}{\partial \mathbf{r}_i^{\alpha}}
    +\mathbf{f}_{T, i}^{\alpha},
    \quad (i=1,\cdots,N; \alpha=1,2),
    \label{eq:equation_of_motion}
\end{equation}
where the three terms on the right-hand side represent, respectively, the frictional force arising from cell–substrate adhesion with friction coefficient~$\eta_i^{\alpha}$, the force derived from the energy $U$, and the active force generated by chiral activity within each cell.

The friction coefficient $\eta_i^{\alpha}$ depends on whether the vertex lies at the cell–cell interface.
For vertices at this interface, where focal adhesions are poorly developed, we set $\eta_i^{\alpha}=\eta$. Here, $\eta$ is the basal friction coefficient accounting for interactions with the surrounding medium and internal friction.
At the free cell periphery, where vertices do not interact with those of the other cell, focal adhesions contribute an additional friction coefficient $\eta_{\rm sub}$, giving $\eta_i^{\alpha}=\eta+\eta_{\rm sub}$.

The total potential energy $U$ consists of three contributions:
$U=U_{\rm int}(\{\mathbf{r}_i^1\})
+U_{\rm int}(\{\mathbf{r}_i^2\})
+U_{\rm adh}(\{\mathbf{r}_i^1\},\{\mathbf{r}_i^2\})$.
The internal potential energy of cell $\alpha$ is given by
\begin{equation}
    \begin{split}
    & U_{\rm int}(\{\mathbf{r}_i^\alpha\})
    = \frac{K_a}{2}\left(A^\alpha-A_0\right)^2 \\
    &+ \frac{K_{\ell}}{2}\sum_{i=1}^N
    \left(\frac{\ell_{i,i+1}^\alpha-\ell_0}{\ell_0}\right)^2
    + K_b\sum_{i=1}^N \left(1-\cos\theta_i^\alpha\right).
    \end{split}
\end{equation}
The three terms describe area, line, and bending elasticity,
with moduli $K_a$, $K_\ell$, and $K_b$, respectively.
For cell $\alpha$, $A^\alpha$ is its area, $\ell_{i,i+1}^\alpha$ is the
length of edge $(i,i+1)$, and $\theta_i^\alpha$ is the angle between
adjacent edges at vertex $i$.
The preferred area and edge length are $A_0$ and $\ell_0$, respectively.

The cell-cell interaction energy between vertices of different cells is given by
\begin{align}
    U_{\rm adh}(\{\mathbf{r}_i^1\},\{\mathbf{r}_i^2\}) = K_{\rm adh}\sum_{i=1}^{N}\sum_{j=1}^{N}\varphi(d_{ij}),
    \label{eq:PotentialEnergyCell}
\end{align}
where $K_{\rm adh}$ is the cell-cell adhesion strength and $d_{ij}$ is the distance between vertex~$i$ of cell~1 and vertex~$j$ of cell~2. The specific form of $\varphi(d)$ is provided in Appendix~A and Fig. \ref{fig:model}(b).

Finally, the active force $\mathbf{f}_{T,i}^{\alpha}$ associated with tank-treading motion acts along the cell periphery and is given by
\begin{equation}
    \mathbf{f}_{T,i}^{\alpha} = -\frac{K_T}{2}\left(\mathbf{r}_{i+1}^{\alpha}-\mathbf{r}_{i-1}^{\alpha}\right),
\end{equation}
where $K_T$ sets the strength of the active force. Since the vertices are indexed counterclockwise along the cell boundary, $\mathbf{f}_{T,i}^{\alpha}$ acts in the clockwise direction for $K_T>0$.

We choose units of length, time, and energy such that $L_0=N\ell_0$, $\eta$, and $K_a$ are all unity~\cite{parameters}.

We first examined whether the tank-treading motion of individual cells could drive doublet rotation, as observed experimentally. At sufficiently high cell–cell adhesion strength $K_{\rm adh}$, clockwise tank-treading induced clockwise doublet rotation (Fig.~\ref{fig:phenomena}(c)). Reducing $K_{\rm adh}$ reversed the direction of doublet rotation to counterclockwise, while individual cells continued to exhibit clockwise tank-treading (Fig.~\ref{fig:phenomena}(d)). This reversal is consistent with experimental observations in which cell–cell adhesion was reduced using an anti-E-cadherin antibody~(Fig.~\ref{fig:phenomena}(b))~\cite{Ishibashi.2026}.

We take the colony center, defined as the midpoint of the two cell centers,
as the origin~$O$~(Fig.~\ref{fig:model}(a)). The signed angular velocity of the
doublet is then
\begin{equation}
    \Omega
    = -\frac{(\mathbf R^\alpha\times\mathbf V^\alpha)_z}
            {|\mathbf R^\alpha|^2},
    \qquad \alpha=1,2,
    \label{eq:Omega}
\end{equation}
where $\mathbf R^\alpha=N^{-1}\sum_{i=1}^{N}\mathbf r_i^\alpha$
is the cell center of cell $\alpha$
and $\mathbf V^\alpha=\dot{\mathbf R}^\alpha$ is its velocity.
The minus sign makes $\Omega$ positive for clockwise rotation.

\begin{figure}[t]
    \centering
    \includegraphics[width=1.0\linewidth]{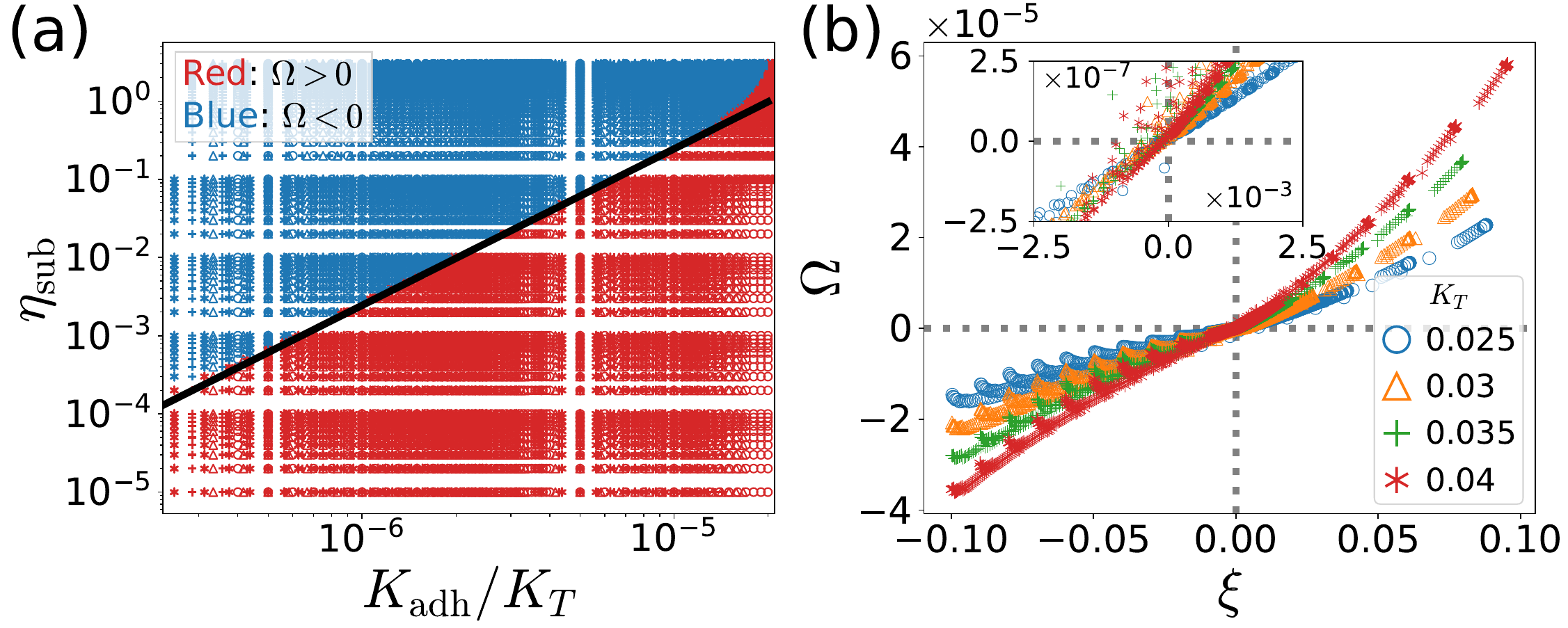}
    \caption{Phase diagram and control parameter for doublet rotation.
        (a) Direction of doublet rotation as a function of
        $\eta_{\mathrm{sub}}$, $K_{\mathrm{adh}}$, and $K_T$.
        The solid line represents the $\Omega=0$ boundary described by Eq.~(\ref{eq:boundaryLine}).
        (b) Doublet angular velocity $\Omega$ as a function of
        the control parameter $\xi=2\gamma-\eta_{\mathrm{sub}}$.
        The symbols correspond to $K_T=0.025$ ($\circ$),
        $0.030$ ($\triangle$), $0.035$ ($+$), and
        $0.040$ ($\ast$)~\cite{parameters}.
    }
    \label{fig:ResultOfKadeta}
\end{figure}

We then studied how $\Omega$ depends on the parameters as shown in Fig.~\ref{fig:ResultOfKadeta} to see the control parameters of the direction of colony rotation.
When internal forces were sufficiently strong, $\Omega$ depended mainly
on $K_{\mathrm{adh}}$, $\eta_{\mathrm{sub}}$, and $K_T$.
Weakening cell--cell adhesion or increasing cell--substrate friction
could reverse doublet rotation from CW to CCW
(Fig.~\ref{fig:ResultOfKadeta}(a)).

For $\eta_{\mathrm{sub}}^c\leq0.1$, the $\Omega=0$ boundary
is well described by
\begin{equation}
\eta_{\mathrm{sub}}^c
= a\left(\frac{K_{\mathrm{adh}}^c}{K_T^c}\right)^2,
\label{eq:boundaryLine}
\end{equation}
where $a\approx2.47\times10^9$ is a constant, and the
superscript $c$ denotes parameter values on the $\Omega=0$
boundary (Fig.~\ref{fig:ResultOfKadeta}(a); see also
Appendix B and Fig.~\ref{fig:model}(c)).
For $\eta_{\mathrm{sub}}^c>0.1$, the boundaries deviate from
Eq.~(\ref{eq:boundaryLine}) and do not appear to collapse
when expressed in terms of $K_{\mathrm{adh}}^c/K_T^c$
(Fig.~\ref{fig:model}(c)).
In what follows, we focus on the parameter range
$\eta_{\mathrm{sub}}\leq0.1$ and
$K_{\mathrm{adh}}/K_T\leq\sqrt{0.1/a}$,
within which the boundary is well described by
Eq.~(\ref{eq:boundaryLine}).

We next investigate what determines the $\Omega=0$ boundary
described by Eq.~(\ref{eq:boundaryLine}).
When the number of vertices $N$ is sufficiently large,
a continuum description should capture our numerical results.
When $\Omega=0$, at steady state, the membrane shape is described by
$\mathbf{r}(s)$, where $-L/2\leq s < L/2$ is a periodic,
oriented arc-length coordinate and $L$ is the membrane perimeter.
We set $s=0$ at the midpoint of the cell–cell interface.

When $\Omega=0$, the tank-treading velocity along the membrane can then be written as
$\mathbf{v}(s)=-v\mathbf{t}(s)$, where $v$ is a spatially uniform
signed scalar velocity and
$\mathbf{t}(s)=\partial_s\mathbf{r}(s)$ is the unit tangent vector (Fig. \ref{fig:model}(a)).
The minus sign is chosen so that CW rotation corresponds to $v>0$.
In the continuum analysis below, we assume that $K_\ell$ is large enough for $\ell^\alpha_{i,i+1}$ to remain close to $\ell_0$.
The steady-state force balance along the membrane at $\Omega=0$ is then given by
\begin{equation}
    \mathbf{0}=\frac{\eta(s)}{\ell_0}v\mathbf{t}(s)
    +\mathbf{f}_{\mathrm{int}}(s)
    +\mathbf{f}_{\mathrm{adh}}(s)
    -K_T\mathbf{t}(s),
    \label{eq:ContinuumEquationAtReversal}
\end{equation}
where $\mathbf{f}_{\mathrm{int}}(s)$ and
$\mathbf{f}_{\mathrm{adh}}(s)$ are the internal and
cell–cell adhesion force densities, respectively.
The local friction coefficient $\eta(s)$ is given by
\begin{equation}
    \eta(s)=
    \begin{cases}
        \eta,
        & -L_{\mathrm{adh}}/2\leq s\leq L_{\mathrm{adh}}/2,\\
        \eta+\eta_{\mathrm{sub}},
        & \text{otherwise}
    \end{cases},
    \label{eq:ContinuumFriction}
\end{equation}
where $L_{\mathrm{adh}}$ is the length of the cell–cell interface.

We found that when $\Omega=0$, the component of the adhesion force
$\mathbf{f}_{\mathrm{adh}}(s)$ normal to the interface was
negligible, whereas its tangential component
$f_{\mathrm{adh}}^t$ remained nonzero and opposed
the tank-treading motion.
We interpret this tangential force as effective friction
arising from cell–cell adhesion and from relative motion
between the membranes.
For a doublet with 180-degree rotational ($C_2$) symmetry,
the two membranes slide in opposite directions along the interface, with a relative tangential speed of $2|v|$.
We therefore model this velocity-dependent force density as
$f_{\mathrm{adh}}^t=2\gamma v/\ell_0$, where $\gamma$ is an
effective cell–cell friction coefficient.

When $\Omega=0$, the cell–cell interface is straight and
perpendicular to the center-to-center vector
$\mathbf{R}^1-\mathbf{R}^2$.
The total tangential adhesion force along the interface,
$F_{\mathrm{adh}}^t$, can then be expressed as
\begin{equation}
F_{\mathrm{adh}}^t=2\gamma vL_{\mathrm{adh}}/\ell_0.
\label{eq:EffectiveAdhesionFrictionC2}
\end{equation}

Integrating Eq.~(\ref{eq:ContinuumEquationAtReversal})
around the entire boundary of cell 1 gives the whole-cell
force balance, in which the integrated internal and active
forces vanish.
Using Eq.~(\ref{eq:EffectiveAdhesionFrictionC2}), we then obtain
the following condition
(see also Eq.~(\ref{eq:ContinuumIntegratedForceFiniteRotation}) with Eq.~(\ref{eq:TotalContinuumAdhesionForce})):
\begin{equation}
    \eta_{\mathrm{sub}}=2\gamma.
    \label{eq:conditionOfOmega0}
\end{equation}
This condition indicates that the $\Omega=0$ boundary is
determined by the balance between cell–substrate friction
and effective cell–cell friction arising from adhesion.

We now derive the angular velocity of doublet rotation by
extending the analysis beyond the $\Omega=0$ case.
We consider steady rotation in which the cells maintain
fixed shapes.
In the frame co-rotating with the doublet, the shape of
cell 1 is therefore described by a time-independent curve
$\mathbf{r}^c(s)$, with its center located at
$
\frac{1}{L}\int_0^L\mathbf{r}^c(s)\,ds=R\,\hat{\mathbf{x}}
$, where $R = |\mathbf{R}^{\alpha}|$. 
In this frame, the membrane velocity is \(-v\mathbf t^c(s)\), with \(\mathbf t^c=\partial_s\mathbf r^c\).
By the $C_2$ symmetry of the doublet, we restrict the
following analysis to cell 1.

Expressed in the frame co-rotating with the doublet at
angular velocity $\Omega$ about its center, the force-balance
equation is given with $\eta_{\mathrm{free}}=\eta+\eta_{\mathrm{sub}}$ by
\begin{equation}
\mathbf{0}=\frac{\eta(s)}{\ell_0}
\left[v\mathbf{t}^c(s)+\Omega J\mathbf{r}^c(s)\right]
+\mathbf{f}_{\mathrm{int}}^c(s)
+\mathbf{f}_{\mathrm{adh}}^c(s)
-\frac{\eta_{\mathrm{free}}}{\ell_0}
v_0\mathbf{t}^c(s),
\label{eq:ContinuumEquationFiniteRotation}
\end{equation}
where $v_0=K_T\ell_0/\eta_{\mathrm{free}}$ is the
signed tank-treading velocity in the absence of cell–cell
adhesion, and $J$ is the matrix representing a
$90^\circ$ counterclockwise rotation.

Integrating Eq.~(\ref{eq:ContinuumEquationFiniteRotation})
around the entire membrane of cell 1 yields the whole-cell
force balance
\begin{equation}
    \ell_0\mathbf{F}_{\mathrm{adh}}^c
    =2\eta_{\mathrm{sub}}v\mathbf{r}_e
    -\eta_{\mathrm{free}}\Omega LR\,\hat{\mathbf{y}},
    \label{eq:ContinuumIntegratedForceFiniteRotation}
\end{equation}
where
$\mathbf{F}_{\mathrm{adh}}^c
=\int_{-L_{\mathrm{adh}}/2}^{L_{\mathrm{adh}}/2}
\mathbf{f}_{\mathrm{adh}}^c(s)\,ds$
and
$\mathbf{r}_e=\mathbf{r}^c(L_{\mathrm{adh}}/2)
=(r_{e,x},r_{e,y})$
denotes the position of one endpoint of the cell–cell interface.

Projecting Eq.~(\ref{eq:ContinuumEquationFiniteRotation})
onto the local tangent $\mathbf{t}^c(s)$ and integrating
around the entire boundary of cell 1 yields the
steady-state tangential force balance
\begin{equation}
    \ell_0 F_{\mathrm{adh}}^{c,t}
    =-2\eta_{\mathrm{free}}A\Omega
    -(\eta_{\mathrm{free}}L-\eta_{\mathrm{sub}}L_{\mathrm{adh}})v
    +\eta_{\mathrm{free}}Lv_0,
    \label{eq:tangentialForceBalance}
\end{equation}
where $A$ is the area of cell 1, and
$F_{\mathrm{adh}}^{c,t}
=\int_{-L_{\mathrm{adh}}/2}^{L_{\mathrm{adh}}/2}
\mathbf{f}_{\mathrm{adh}}^c(s)\cdot\mathbf{t}^c(s)\,ds$
is the integrated tangential adhesion force.

In deriving the force-balance equations above, we used
the $C_2$ symmetry of the cell doublet.
Assuming that the separation between the apposed membranes
of the two cells is sufficiently small, we take the doublet
center to coincide with the midpoint of the cell–cell interface.
This midpoint remains approximately stationary over time,
and we set $\mathbf{r}^c(0)=0$.
Along the cell–cell interface, the cell shape then satisfies
the symmetry relation
$
\mathbf{r}^c(-s)=-\mathbf{r}^c(s).
$
Furthermore, applying the action–reaction law to the
cell–cell adhesion forces gives
$
\mathbf{f}_{\mathrm{adh}}^c(-s)
=\mathbf{f}_{\mathrm{adh}}^c(s).
$

To solve Eqs.~(\ref{eq:ContinuumIntegratedForceFiniteRotation})
and~(\ref{eq:tangentialForceBalance}) for $\Omega$ and $v$,
we extend the effective friction model in
Eq.~(\ref{eq:EffectiveAdhesionFrictionC2})
from $\Omega=0$ to $\Omega\neq0$ by writing the
cell–cell adhesion force as
\begin{equation}
    \ell_0\mathbf{f}_{\mathrm{adh}}^c(s)
    =2\gamma v\mathbf{t}^c(s)+h\mathbf{n}^c(s),
    \label{eq:ContinuumAdhesionModel}
\end{equation}
where the first term describes the effective friction
opposing the relative tank-treading motion of the two
apposed membranes, and the second term represents
the normal component with uniform strength $h$,
acting along $\mathbf{n}^c(s)=-J\mathbf{t}^c(s)$,
which is similar to odd slip at chiral active surfaces~\cite{Hosaka.2026}.
Equation~(\ref{eq:ContinuumAdhesionModel}) is consistent
with the even symmetry of the adhesion force.

Integrating Eq.~(\ref{eq:ContinuumAdhesionModel})
over the cell–cell interface gives the total adhesion force
\begin{equation}
    \ell_0\mathbf{F}_{\mathrm{adh}}^c
    =4\gamma v\mathbf{r}_e-2hJ\mathbf{r}_e.
    \label{eq:TotalContinuumAdhesionForce}
\end{equation}
Only the first term contributes to doublet rotation.
Projecting Eq.~(\ref{eq:ContinuumAdhesionModel}) onto
the local tangent and integrating along the cell–cell
interface yields
\begin{equation}
    F_{\mathrm{adh}}^{c,t}
    ={2\gamma vL_{\mathrm{adh}}}/{\ell_0}.
    \label{eq:tangentialAdhesionForce}
\end{equation}

We obtain the main results of this study by substituting
Eqs.~(\ref{eq:TotalContinuumAdhesionForce})
and~(\ref{eq:tangentialAdhesionForce})
into Eqs.~(\ref{eq:ContinuumIntegratedForceFiniteRotation})
and~(\ref{eq:tangentialForceBalance}), respectively.
Solving the resulting equations gives the doublet angular velocity
\begin{equation}
    \Omega = \frac{2Lr_e^2v_0}{\Delta}\xi
    \label{eq:ContinuumOrbitalVelocitySolution}
\end{equation}
and the tank-treading velocity
\begin{equation}
    v = \frac{(\eta_{\mathrm{sub}}+\eta)RL^2(-r_{e,y})}{\Delta}v_0,
    \label{eq:ContinuumTangentialVelocitySolution}
\end{equation}
where $r_e^2=|\mathbf{r}_e|^2$,
\begin{equation}
    \xi = 2\gamma-\eta_{\mathrm{sub}},
    \label{eq:TheoreticalReversalCondition}
\end{equation}
and
$\Delta = 4\xi Ar_e^2
    -\left[\xi L_{\mathrm{adh}}+(\eta_{\mathrm{sub}}+\eta)L\right]LRr_{e,y}.$
The same calculation gives $h=-\xi v r_{e,x}/r_{e,y}$
for the amplitude of the normal component of the adhesion force.

As $r_{e,y}<0$ and $\Delta>0$ (Appendix C), $v$ has the same sign as
$v_0$, so the tank-treading motion remains CW for the
clockwise driving considered here.
In contrast, $\Omega$ changes sign when $\xi$
changes sign (Fig.~\ref{fig:ResultOfKadeta}(b)).
The doublet rotates CW ($\Omega>0$) when effective
cell–cell friction dominates ($\xi>0$), and CCW
($\Omega<0$) when cell–substrate friction dominates ($\xi<0$).
At $\xi=0$, $\Omega=0$ and $v=v_0$, even in the presence
of cell–cell adhesion, provided that $r_{e,y}\neq0$.
These theoretical consequences 
are consistent with the experiments in which reducing cell-cell adhesion reversed the direction of colony rotation~(Fig.~\ref{fig:phenomena}(a,b)).

\begin{figure}[b]
    \centering
    \includegraphics[width=1.0\linewidth]{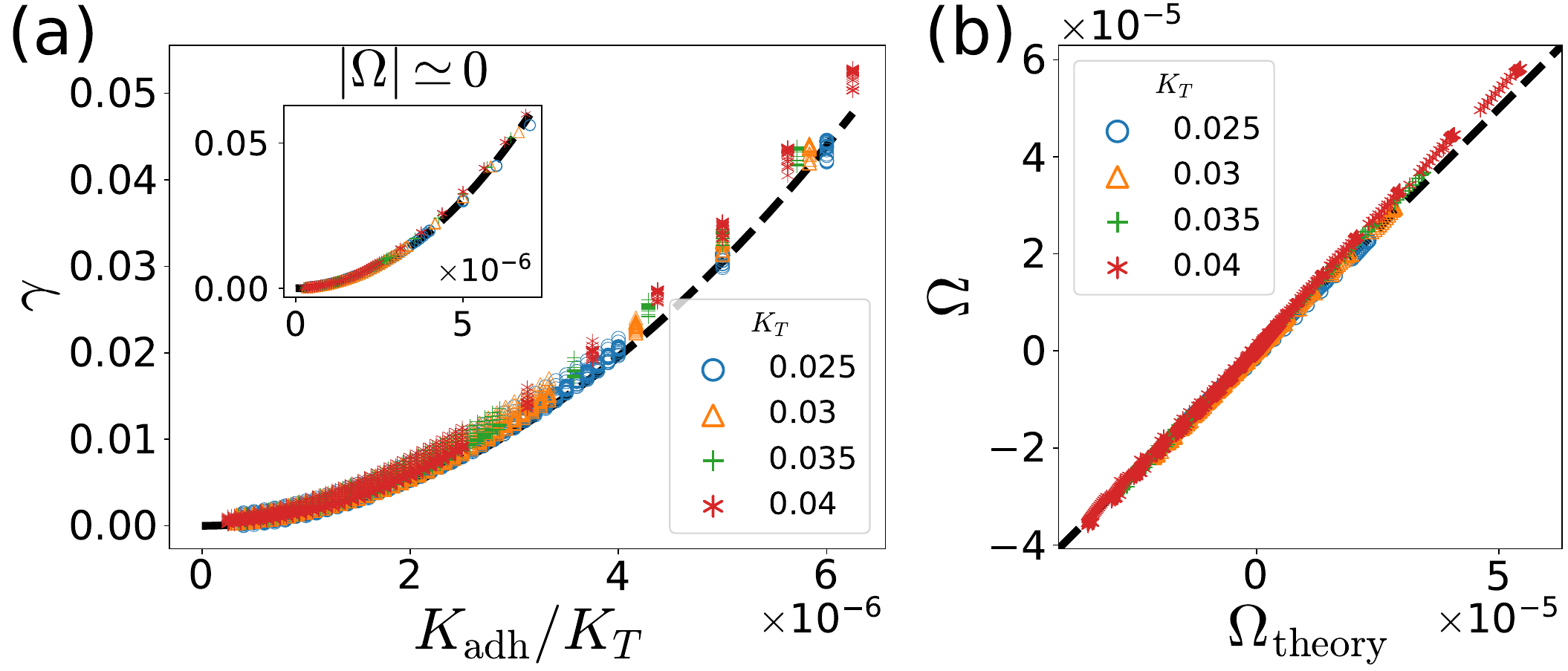}
    \caption{Effective friction coefficient $\gamma$ and doublet rotation velocity~$\Omega$. 
        (a) Comparison of effective friction obtained numerically $\gamma_{\mathrm{num}}$ ($\circ$, $\triangle$, $+$, $\ast$) and $\gamma$ given in Eq.~(\ref{eq:DimensionalEffectiveFrictionCoefficient})(dashed line). inset: plot for $|\Omega|\simeq0$.
        (b) Angular velocity $\Omega$ obtained numerically plotted against $\Omega_{\rm theory}$ obtained by Eq.~(\ref{eq:ContinuumOrbitalVelocitySolution}) with the parameters for the cell shape taken from the simulation.
        The dashed line indicates $y=x$.
    }
    \label{fig:ForceBalance}
\end{figure}

We now compare the theoretical predictions with the numerical
results. Once the effective friction coefficient $\gamma$ is
known, the $\Omega=0$ boundary can be determined from
Eq.~(\ref{eq:conditionOfOmega0}).
Because deriving $\gamma$ directly from the model is beyond
the scope of this study, 
we inversely inferred it from Eq.~(\ref{eq:boundaryLine}) as
\begin{equation}
    \gamma=\frac{a}{2}\left(\frac{ K_{\mathrm{adh}}}{K_T}\right)^2
    \label{eq:DimensionalEffectiveFrictionCoefficient}
\end{equation}
See Appendix D for deriving this form. 

For $|\Omega|\simeq0$, the effective friction coefficient $\gamma$ obtained numerically $\gamma_{\mathrm{num}}$ (Appendix D) agrees well with Eq.~(\ref{eq:DimensionalEffectiveFrictionCoefficient}),
using the value of $a$ obtained from the boundary fit in
Eq.~(\ref{eq:boundaryLine})
(inset of Fig.~\ref{fig:ForceBalance}(a)).
We then extended the comparison to all data away from
$\Omega=0$ and found reasonably good agreement
(Fig.~\ref{fig:ForceBalance}(a)).
We therefore use Eq.(\ref{eq:DimensionalEffectiveFrictionCoefficient})
together with the cell-shape parameters  $A,L,L_{\rm adh},R,$ and $\mathbf r_e$ from the simulation
to predict $\Omega$ and $v$, 
and found that the continuum model reproduces the angular velocity $\Omega$ [Eq. (\ref{eq:ContinuumOrbitalVelocitySolution}), Fig. \ref{fig:ForceBalance}(b)] and tank-treading velocity $v$ [Eq. (\ref{eq:ContinuumTangentialVelocitySolution}), Fig. \ref{fig:model}(f)] of the discrete model.

Regardless of the underlying microscopic mechanism, cell--cell adhesion
can give rise to a velocity-dependent tangential force that can be
described macroscopically as cell--cell friction.
In the right-hand cell of a side-by-side doublet, clockwise tank-treading
moves the membrane upward along the shared interface. Cell--cell friction
opposes this sliding, pulling the cell downward, while net cell--substrate
friction at its outer edge acts upward. The doublet rotates clockwise
when cell--cell friction dominates ($\xi>0$) and counterclockwise when
cell--substrate friction dominates ($\xi<0$). Selectively weakening force
transmission at one interface could therefore reverse rotation.
Consistent with this prediction, disrupting $\alpha$-catenin, which links
the E-cadherin adhesion complex to the cytoskeleton and is supposed to be responsible for the force transmission between them, reversed colony
rotation~\cite{Ishibashi.2026}.

Previous studies have suggested that E-cadherin-mediated adhesion can indeed transmit tangential forces when cells or tissues slide past one another~\cite{Smutny.2017,Noordstra.2023}.
The reduction in shear viscosity observed in epithelial
monolayers following E-cadherin
inhibition~\cite{McCord.2026}
may partly reflect a weakening of this frictional coupling.
Such adhesion-mediated force transmission may also contribute
to left–right asymmetry in tissue movements.
In the \textit{Drosophila} hindgut,
E-cadherin accumulation differs between junctions tilted
to the left and those tilted to the right, potentially
leading to differences in tangential force transmission
between the two sets of junctions~\cite{Taniguchi.2011}.
Studying the collective cell behaviors that arise from tangential force transmission through cell–cell adhesions could offer new insight into tissue organization.

\begin{acknowledgments}
We thank the members of the Laboratory for Physical Biology at RIKEN BDR for their valuable input. 
We acknowledge support by the RIKEN Information systems division for the use of the Supercomputer HOKUSAI BigWaterfall2.
This work was supported by JSPS KAKENHI Grant (23K14186, 22KJ3145, and 22J01009 to TI; 22H05170, 23H02455, 25K22443, and 26H02374 to TS),
JST SPRING (JPMJSP2138 to RN), JST ACT-X (JPMJAX2423 to TI), and JST CREST (JPMJCR1852 to TS).
RN and TI were supported by the RIKEN Programs for Young Scientists. 
\end{acknowledgments}

% ============================
% References
% ============================
% \bibliographystyle{apsrev4-2}
\bibliography{references} % references.bib

% ============================
% End Matter
% ============================
% \newpage
% \clearpage\ref{}

\section{End Matter}

\begin{figure}[t]
    \includegraphics[width=\linewidth]{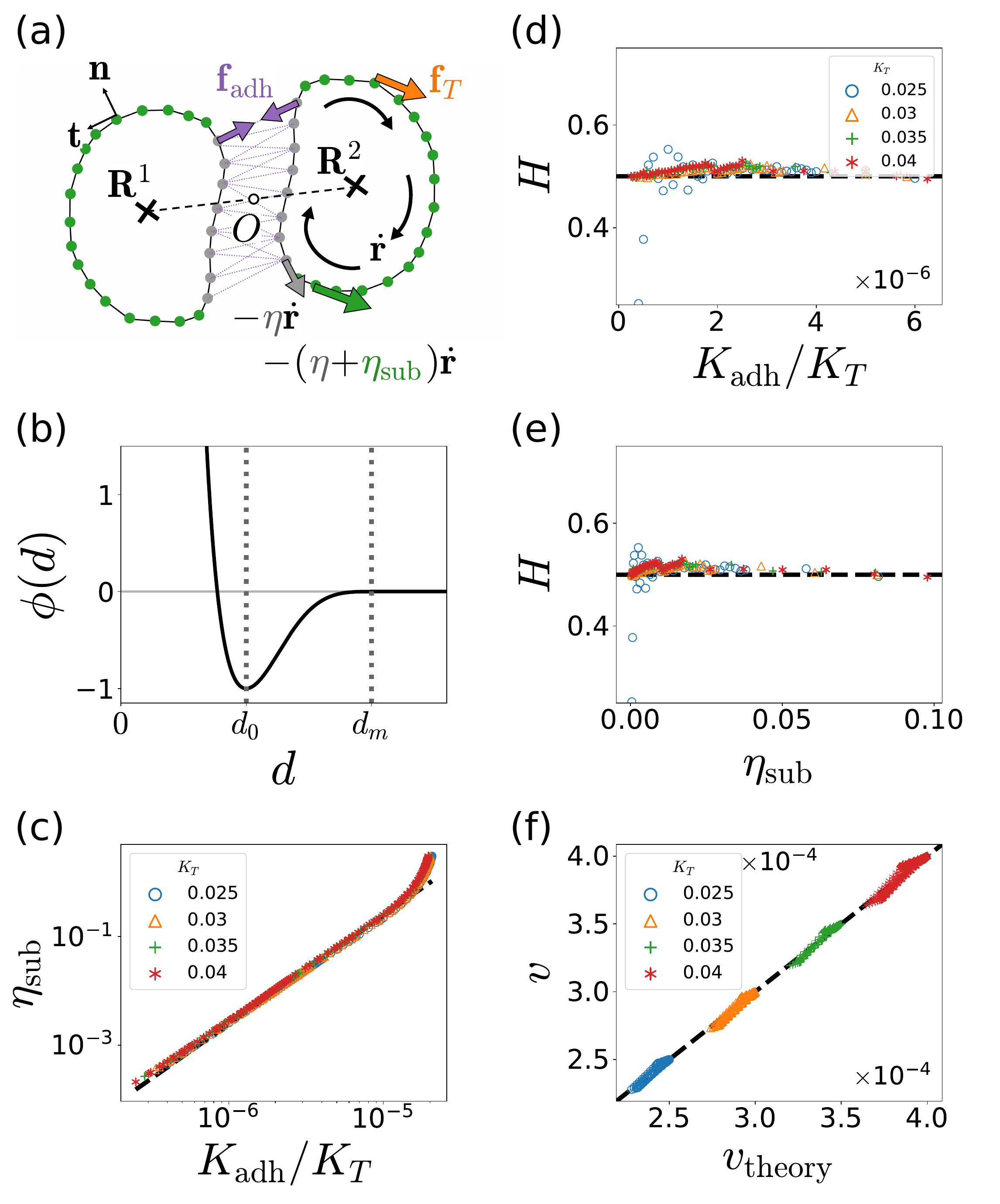}
    \caption{Model schematic, adherent interaction, $\Omega=0$ boundary, auxiliary function, and tank-treading velocity.
        (a) Schematic representation of the model. Crosses indicate the mean vertex positions $\mathbf R^1$ and $\mathbf R^2$. The origin $O$ is located at the doublet center, $(\mathbf R^1+\mathbf R^2)/2$. Black arrows indicate the unit tangent $\mathbf t$ and outward unit normal $\mathbf n$. Purple arrows show cell-cell adhesion forces, orange arrow shows the active force, and gray and green arrows indicate the frictional force at the cell-cell interface and free periphery.
        (b) Adherent interaction potential between vertices of two cells. 
        (c) Parameter values on $\Omega=0$ boundary. The dashed line represents Eq.~(\ref{eq:boundaryLine}).
        (d,e) Numerically estimated auxiliary function $H$ used to construct a general expression for $\gamma$. The dashed line represents $H=1/2$.
        (f) Numerically obtained tank-treading velocity $v$ plotted against the theoretical prediction $v_{\mathrm{theory}}$, calculated from Eq.~(\ref{eq:ContinuumTangentialVelocitySolution}) using cell-shape parameters obtained from the simulations. The dashed line indicates $y=x$.
    }
    \label{fig:model}
\end{figure}

\paragraph{Appendix A: The potential function for cell-cell adhesion.}
In the cell-cell interaction potential in Eq.~(\ref{eq:PotentialEnergyCell}),  we use the following specific function for $\varphi(d)=\psi(d)w(d)$ with 
Morse potential $\psi(d)$ and a smooth cutoff function $w(d)$ given by~\cite{Torres-Sanchez.2022}
\begin{equation}
\psi(d)
=
\left[
1-\exp\left(\frac{d_0-d}{d_1}\right)
\right]^2-1,
\end{equation}
and
\begin{align}
w(d)=
\begin{cases}
    1, \quad (d\leq d_0),\\
    \bigl(\frac{d_{\max}-d}{d_{\max}-d_0}\bigr)^3
\bigl[
6\left(\frac{d_{\max}-d}{d_{\max}-d_0}\right)^2
-15\left(\frac{d_{\max}-d}{d_{\max}-d_0}\right)
+10
\bigr],\\
\qquad(d_0<d<d_{\max}), \\
0 \quad (d\geq d_{\max})
\end{cases} 
\end{align}
with $d_1=(d_{\max} -d_0)/3$,
where $d_0$ and $d_{\max}$ are non-dimensional distance parameters (Fig. \ref{fig:model}(b)).
We used $d_0=0.0038$ and $d_{\max}=0.0076$ (corresponding to $0.6\mu\mathrm{m}$ and $1.2\mu\mathrm{m}$, respectively)~\cite{Torres-Sanchez.2022}.

\paragraph{Appendix B: Parameter values on the $\Omega=0$ boundary.}
The parameter values $(K_{\mathrm{adh}}^c,\eta_{\mathrm{sub}}^c,K_T^c)$ corresponding to $\Omega=0$ were estimated by linear interpolation between neighboring simulation points with opposite signs of $\Omega$. The resulting boundaries for different values of $K_T$ are shown in Fig.~\ref{fig:model}(c), together with the line given by Eq.~(\ref{eq:boundaryLine}). The coefficient $a$ was determined by least-squares fitting over the range $\eta_{\mathrm{sub}}^c\leq0.1$. 

For the inset of Fig.~\ref{fig:ForceBalance}(a), we used the simulation parameter sets employed in the interpolation.

\paragraph{Appendix C: Positivity of $\Delta$.}
The torque balance about the doublet center gives
\begin{equation}
    I\Omega+C(v-v_0)=0,
    \label{eq:torqueBalance}
\end{equation}
where $I=\oint\eta(s)|\mathbf r^c|^2\,ds$ and
$C=\oint\eta(s)(J\mathbf r^c)\cdot\mathbf t^c\,ds
=2\eta_{\mathrm{free}}A$.
Eliminating $\Omega$ between Eq. (\ref{eq:torqueBalance}) and the tangential balance obtained from Eqs.~(\ref{eq:tangentialForceBalance})
and~(\ref{eq:tangentialAdhesionForce}) yields,
\begin{equation}
    \frac{v}{v_0}
    =\frac{k+\eta_{\mathrm{sub}}L_{\mathrm{adh}}}
          {k+2\gamma L_{\mathrm{adh}}},
\end{equation}
where
\begin{equation}
    k=\oint\eta(s)\left|
        \mathbf t^c-\frac{C}{I}J\mathbf r^c
    \right|^2 ds
    >0
    \label{eq:k}
\end{equation}
Combining the force balance
[Eqs.~(\ref{eq:ContinuumIntegratedForceFiniteRotation})
and~(\ref{eq:TotalContinuumAdhesionForce})]
with the tangential balance
[Eqs.~(\ref{eq:tangentialForceBalance})
and~(\ref{eq:tangentialAdhesionForce})]
to eliminate $\Omega$ gives
\begin{equation}
    \Delta v=\eta_{\mathrm{free}}L^2R(-r_{e,y})v_0.
\end{equation}
Since $R>0$, $r_{e,y}<0$, and $v/v_0>0$, it follows that $\Delta>0$.

\paragraph{Appendix D: Estimation of $\gamma$ on the $\Omega=0$ boundary.}
On the $\Omega=0$ boundary, the effective friction coefficient $\gamma$
must be consistent with both Eqs.~(\ref{eq:boundaryLine})
and~(\ref{eq:conditionOfOmega0}).
Thus, a general expression for $\gamma$ can be written as
\begin{equation}
\gamma
=\frac{\eta_{\mathrm{sub}}}{2}
+H\left[
a\left(\frac{K_{\mathrm{adh}}}{K_T}\right)^2
-\eta_{\mathrm{sub}}
\right],
\label{eq:SI_GammaGeneral}
\end{equation}
where $H=H(K_{\mathrm{adh}},K_T,\eta_{\mathrm{sub}})$
is an unknown auxiliary function.
On this boundary, $H$ satisfies
\begin{equation}
H=\frac{1}{2}
-\frac{\partial\gamma}{\partial\eta_{\mathrm{sub}}},
\label{eq:SI_GammaDerivative}
\end{equation}
where the partial derivative is taken at fixed $K_{\mathrm{adh}}$ and $K_T$.

Using Eq.~(\ref{eq:SI_GammaDerivative}), we estimated $H$
numerically from the simulation parameter sets employed
in the interpolation described in Appendix B.
To evaluate the derivative, we used the 
effective friction coefficient $\gamma_{\mathrm{num}}$ obtained numerically.
Here, $\gamma_{\mathrm{num}}$ is calculated from
Eq.~(\ref{eq:TotalContinuumAdhesionForce})
using the values of $\mathbf{F}_{\mathrm{adh}}$,
$\mathbf{r}_e$, and $v$ obtained from the simulations.
We found $H\simeq1/2$, with little dependence on
$K_{\mathrm{adh}}$, $\eta_{\mathrm{sub}}$, or $K_T$
(Fig.~\ref{fig:model}(d,e)).
Substituting $H\simeq1/2$ into Eq.~(\ref{eq:SI_GammaGeneral})
yields Eq.~(\ref{eq:DimensionalEffectiveFrictionCoefficient}).

\end{document}